\documentclass[pre,twocolumn,english,superscriptaddress,floatfix,longbibliography]{revtex4-2}

\usepackage[utf8]{inputenc}
\usepackage[T1]{fontenc}
\usepackage[english]{babel}

\usepackage{amsmath}
\usepackage{amssymb}
\usepackage{bm}
\usepackage{siunitx}

\usepackage{graphicx}

\usepackage{xcolor}
\usepackage{comment}
\usepackage{etoolbox}

\definecolor{myorange}{RGB}{255,165,0}

\usepackage{microtype}
\usepackage{hyperref}

\begin{document}

\title{Plasticity in heat affected zones of
additively manufactured metallic glasses}

\author{Dmytro Khomenko}
\thanks{These authors contributed equally to this work.}
\affiliation{NOMATEN Centre of Excellence, National Center for Nuclear Research, ul. A. So\l{}tana 7, 05-400 Swierk/Otwock, Poland.}

\author{Anshul D. S. Parmar}
\thanks{These authors contributed equally to this work.}
\affiliation{NOMATEN Centre of Excellence, National Center for Nuclear Research, ul. A. So\l{}tana 7, 05-400 Swierk/Otwock, Poland.}

\author{Amin Esfandiarpour}
\affiliation{NOMATEN Centre of Excellence, National Center for Nuclear Research, ul. A. So\l{}tana 7, 05-400 Swierk/Otwock, Poland.}

\author{Michael L. Falk}
\affiliation{Department of Materials Science and Engineering, Johns Hopkins University, Baltimore, MD 21218, USA}
\affiliation{Department of Mechanical Engineering, Johns Hopkins University, Baltimore, MD 21218, USA}
\affiliation{Department of Physics and Astronomy, Johns Hopkins University, Baltimore, MD 21218, USA}
\affiliation{Hopkins Extreme Materials Institute, Johns Hopkins University, Baltimore, MD 21218, USA}

\author{Silvia Bonfanti}
\email{silvia.bonfanti@ncbj.gov.pl}
\affiliation{NOMATEN Centre of Excellence, National Center for Nuclear Research, ul. A. So\l{}tana 7, 05-400 Swierk/Otwock, Poland.}

\begin{abstract}
Metallic glasses are non-equilibrium materials whose structure and mechanical properties depend on the thermal history. This history is particularly important in additive manufacturing, where repeated thermal cycles in the heat affected zones can induce partial crystallization, producing crystalline-amorphous interfaces whose role in plastic deformation remains poorly understood at the atomic scale. 
Here, we study the atomistic mechanisms that govern the mechanical response of partially crystallized metallic glasses under additive manufacturing-like thermal histories. 
Using a realistic model of crystalline-amorphous CuZr, prepared through a hybrid Monte Carlo protocol, we investigate the effects of cooling rate, repeated thermal cycling, and crystalline fraction on subsequent plastic deformation. 
Our results show that crystal growth above the glass transition is largely insensitive to the initial preparation history. Furthermore, repeated thermal cycling increases the crystalline fraction, 
enhancing stiffness and shifting yielding to lower strains 
while leaving the maximum stress approximately unchanged. 
Remarkably, despite the marked elastic difference between the two phases, plastic deformation does not preferentially  localize at the crystalline–amorphous interface. Shear bands develop instead within the surrounding glass, consistent with local mechanical measurements showing no interfacial softening or enhanced plastic strain. 
These results reveal how thermal history governs the mechanical response of partially crystallized metallic glasses and clarify the role of crystalline-amorphous regions in additively manufactured metallic glasses.
\end{abstract}

% ==================================================
% KEYWORDS
% ==================================================

\maketitle

\section{Introduction}

Metallic glasses (MGs) are intrinsically non-equilibrium materials: their structure and mechanical response retain a memory of their thermal history~\cite{Cheng2011Structure,Qiao2019Heterogeneities,makinen2025bayesian}. Additive manufacturing (AM) provides an extreme, multiscale processing testbed for this history dependence, exposing metallic glasses to thermal paths considerably more complex than those encountered in conventional casting~\cite{sohrabi2021char,zhang2021zrcu50,Ren2025AMReview,Sohrabi2024Manufacturing,bonfanti2025recent}.
In laser-based AM, metallic powders are locally melted and rapidly solidified, with cooling rates of order $10^{3}$--$10^{8}$~K/s. Heat also propagates into the surrounding solid material without causing melting, forming a heat-affected zone (HAZ) around each melt pool. This region can undergo repeated heating and cooling as neighboring tracks and subsequent layers are deposited~\cite{liu2020,madge2021,zrodowski2023,Yang2025LaserAM,Shen2018LaserCrystallization,
Hadibeik2024HeatInput}. 
The final structural state thus depends not only on the initial cooling rate, but also on the time spent in temperature ranges where structural relaxation, nucleation, and crystal growth can occur~\cite{ouyang2021cryst,Ericsson2021Crystallization,yang2022,sohrabi2024cryst,best2019periodicity,jiang2022,luo2026data}.
Partial crystallization in the HAZ remains a major challenge for producing fully amorphous metallic-glass components by AM~\cite{liu2020,sohrabi2024cryst,Best2022StructuralAnalysis,Pacheco2020ThermalStability}. When crystalline nuclei are present, reheating above the glass transition temperature $T_g$ can promote their growth into the surrounding supercooled liquid~\cite{liu2020,madge2021}. Upon cooling, the remaining liquid vitrifies, leaving crystalline regions embedded in the amorphous matrix and separated from it by crystalline–amorphous interfaces.

The presence of crystalline regions can significantly affect the mechanical response of metallic glasses, introducing additional structural and elastic heterogeneity \cite{Qiao2016Composites,Hofmann2008Composites}. 
Previous atomistic studies have shown that crystalline–amorphous interfaces can act as preferential sites for plastic deformation, particularly when the interface is mechanically weak~\cite{shi2008,kalcher2017,Feng2019InterfaceShear,Cui2018InterfaceShear,
Song2017Nanolaminates}. 
Other studies have shown that crystalline phases can modify shear-band formation and the overall mechanical response of metallic glass composites~\cite{Pauly2009Heterogeneities,Sopu2018Nanolaminates,wang2021,Lyu2021,Amigo2024Nanolaminates}.
At the same time, structural and elastic heterogeneities 
within the glass phase itself play an important role in 
determining the spatial organization of plastic 
deformation~\cite{Ding2014SoftSpots,Wang2018ElasticHeterogeneity,Wang2018SoftSpots}. 

Previous studies on amorphous--crystalline metallic composites have mainly focused on the mechanical interaction between pre-existing crystalline inclusions and the glassy matrix. 
Here, we address a different question: how does the thermal 
history driving the formation and evolution of the 
crystalline--amorphous microstructure determine its subsequent mechanical response? This question remains largely unexplored in the context of AM, where repeated thermal cycling modifies both the crystalline fraction and the structural state of the surrounding glass. 

To address this question, we use molecular dynamics simulations of a periodic crystalline--amorphous laminate as a minimal atomistic model of a partially crystallized region within the HAZ, without explicitly reproducing the thermal gradients across the entire HAZ. A CuZr B2 crystalline slab is embedded between two amorphous regions, forming two equivalent interfaces. The key advantage of this model is that it provides access to a single, well-defined amorphous--crystalline building block, allowing us to isolate how preparation history controls both interface stability and the underlying population of plastic precursors. This makes it possible to distinguish whether yielding originates from a mechanically weak interface or from soft regions already encoded in the surrounding glass.

We first measure interface velocity and roughness versus temperature and identify the regime of crystal growth.
We then apply short thermal treatments representing local 
reheating and deform the resulting inherent structures by 
athermal quasistatic shear. Two control variables are varied: 
thermal exposure and crystalline fraction. Using a controlled 
CuZr crystalline--amorphous interface, we follow the connection 
between interface growth, repeated thermal cycling, and the 
subsequent mechanical response in terms of stiffness, yielding, 
and spatial plastic localization. We show that crystal growth 
above $T_g$ is largely insensitive to the initial preparation 
history. Repeated thermal cycling increases the crystalline 
fraction, enhancing stiffness and shifting yielding to lower 
strains while leaving the maximum stress approximately unchanged. 
By comparing systems with increasing and constant crystalline 
fractions, we demonstrate that these changes are primarily 
governed by crystal growth. Remarkably, thermal cycling can 
substantially alter the crystalline fraction and macroscopic 
mechanical response without creating a mechanically weak 
interface. Local mechanical measurements reveal neither 
interfacial softening nor enhanced effective plastic strain. 
Instead, shear localization remains governed predominantly 
by the structural state of the glassy phase. This establishes 
a direct link between thermal processing, phase evolution, 
and deformation in partially crystallized metallic glasses, 
highlighting the importance of controlling both the crystalline 
fraction and the structural state of the glass during additive 
manufacturing.

\section{Simulation protocol and Methods}
\begin{figure}[]
\centering
\includegraphics[width=0.5\textwidth]{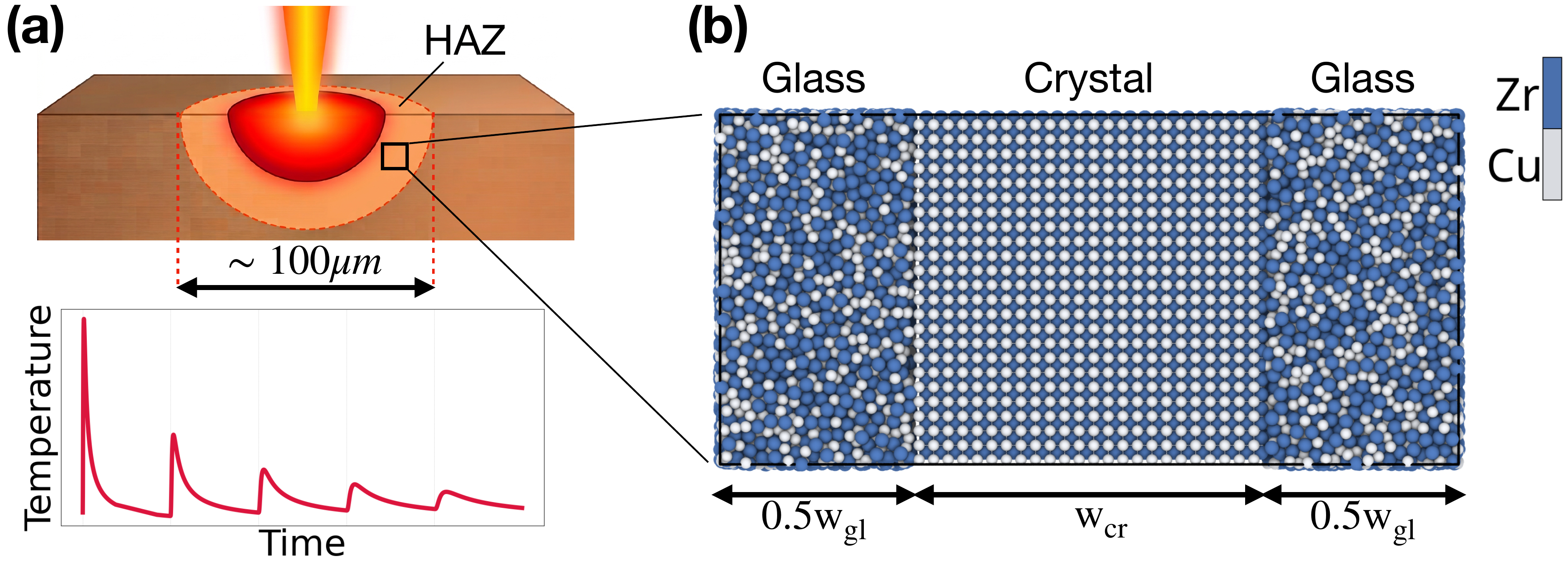}

  \caption{Schematic illustration of the simulation setup. (a) During laser powder bed fusion (LPBF), localized laser heating creates a melt pool surrounded by a heat-affected zone (HAZ), where partial crystallization may occur. (b) Atomistic model consisting of a CuZr B2 crystal slab embedded between two amorphous regions, forming two crystalline--amorphous interfaces.}
  \label{fig:scheme}
   \vspace{-0.4 cm}
\end{figure}

\paragraph{Crystalline-amorphous model}
The crystalline--amorphous interface was modeled using a nanolaminate geometry in which a crystalline CuZr B2 slab was placed at the center of the simulation box and surrounded by amorphous material on both sides along the $x$ direction, resulting in two equivalent crystalline--amorphous interfaces located at $x=\pm d$ (Fig.~\ref{fig:scheme}). The resulting system contained 207,648 atoms, with simulation box dimensions of approximately $590\times78\times78$~\AA, and periodic boundary conditions were applied in all three Cartesian directions. The crystalline--amorphous interfaces correspond to the $(100)$ crystallographic plane. This geometry provides two identical interfaces within a single periodic simulation cell. All interatomic interactions were described using the embedded-atom method (EAM) potential developed in Ref.~\cite{PhysRevLett.102.245501}.
The crystalline region was generated using the Atomsk software package~\cite{atomsk} by constructing a CuZr B2 crystal consisting of $24\times24\times24$ unit cells, corresponding to 27\,648 atoms. For the employed interatomic potential, the melting temperature of the CuZr B2 phase was determined independently using solid--liquid coexistence simulations to be $T_m=\SI{1170}{K}$.

The initial crystalline slab was kept fixed throughout the high-temperature equilibration and subsequent cooling, preventing it from melting and allowing it to serve as a persistent crystalline template, and at the same time eliminate any interfacial instabilities from the initial step.
The liquid part of the system was initialized with random atomic positions and equilibrated at $T=$ \SI{2000}{K} for \SI{0.5}{ns} in the $NPT$ ensemble while keeping the $y$ and $z$ box dimensions fixed. The liquid was subsequently cooled to \SI{1500}{K} over \SI{0.1}{ns} and equilibrated for an additional \SI{1}{ns}.

\begin{figure}
    \centering
\includegraphics[width=0.5\textwidth]{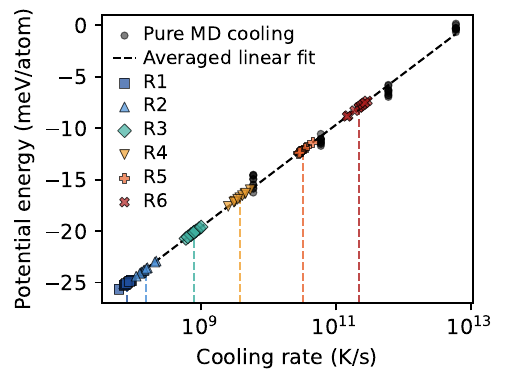} 
    \caption{Estimated cooling rates for different SGCMC + MD simulations (R1-R6). Gray points correspond to pure MD simulations. The potential energy is shifted such that its zero is at \SI{-4.940}{eV}.}
    \label{fig:C}
    \vspace{-0.6 cm}
\end{figure}

Glass formation was then carried out using a hybrid molecular dynamics (MD)  and semi-grand canonical Monte Carlo (SGCMC) protocol. The MD integration timestep was \SI{1}{fs}, and the SGCMC chemical-potential difference was set to $\Delta\mu=-2.69~\mathrm{eV}$.  The system was cooled from \SI{1500}{K} to \SI{300}{K} in temperature increments of \SI{100}{K}. At each temperature, the system was first cooled for \SI{0.05}{ns} and then equilibrated for \SI{0.15}{ns}, giving a total simulation time of \SI{0.2}{ns} per temperature interval. SGCMC transmutations were performed periodically during this process, with the frequency and fraction of atoms selected for transmutation varied between protocols, as summarized in Table~\ref{tab:cooling_protocols}. Based solely on the elapsed MD simulation time, this procedure corresponds to a nominal cooling rate of $5\times10^{11}$~K/s. However, the SGCMC transmutations provide additional configurational relaxation that is not reflected in the physical MD time, allowing the system to reach structural states equivalent to those obtained by conventional MD at substantially slower cooling rates. By comparing the inherent-state energies of glasses prepared using the present protocol with those obtained by conventional MD. The corresponding effective cooling rates were estimated from this comparison and are reported in Table~\ref{tab:cooling_protocols}. Depending on the SGCMC parameters, the effective cooling rates range from approximately $8\times10^7$ to $2.2\times10^{11}$~K/s (see also Fig.~\ref{fig:C}).

Finally, the constraints on the initial crystalline slab were removed, and the entire system was equilibrated at \SI{300}{K} for an additional \SI{0.1}{ns} to allow the system to relax without any artificial constraints.

\begin{table}[t]
\centering
\caption{SGCMC parameters and corresponding effective cooling rates for the six preparation protocols.}
\label{tab:cooling_protocols}
\begin{tabular}{lccc}
\hline
 & Swap interval & Swap fraction &  Cooling rate (K/s) \\
\hline
R1 & 10   & 1.00 & $8.09\times10^{7}$ \\
R2 & 50   & 1.00 & $1.53\times10^{8}$ \\
R3 & 250  & 1.00 & $7.88\times10^{8}$ \\
R4 & 1000 & 1.00 & $3.80\times10^{9}$ \\
R5 & 1000 & 0.10 & $3.28\times10^{10}$ \\
R6 & 1000 & 0.01 & $2.19\times10^{11}$ \\
\hline
\end{tabular}
\end{table}

\paragraph{Thermal Cycles} The resulting configuration after the first cooling procedure was subsequently subjected to thermal cycling. The system was instantaneously heated from \SI{300}{K} to \SI{900}{K} and then cooled back to \SI{300}{K} using the same stepwise cooling protocol described above. 
This heating--cooling procedure was performed three times, 
resulting in four configurations corresponding to the initial 
cooling (Cycle 1) and the three subsequent thermal cycles 
(Cycles 2--4). 
The configurations obtained after each cycle were subsequently compared to investigate the evolution of the crystalline--amorphous structure and its mechanical properties.

\begin{figure*}[htbp]
    \centering
    \includegraphics[width=\textwidth]{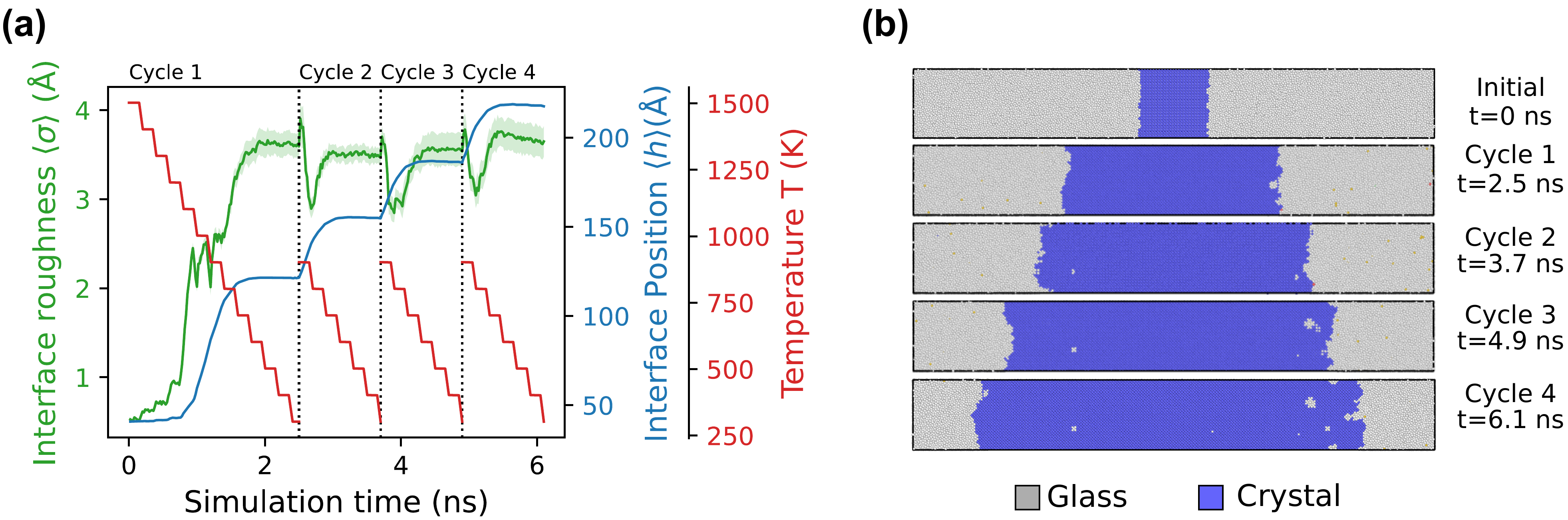} 
    \caption{(a) Surface roughness, interface position and temperature over cycles. (b) Snapshot of the initial system and after the 1st, 2nd, 3rd and 4th thermal cycles. Particles identified as belonging to a B2 crystalline environment by common-neighbor analysis (CNA) are shown in blue, while particles not classified as crystalline are shown in gray. }
    \label{fig:main_figure}
\end{figure*}

\paragraph{Athermal quasistatic shear}
To study the mechanical response, the prepared configurations were first quenched to their inherent structures using conjugate-gradient energy minimization. This procedure removes thermal fluctuations and brings the systems to mechanical equilibrium, thereby providing well-defined initial states for athermal deformation.

We then performed constant-volume athermal quasistatic shear (AQS)
simulations on the minimized configurations. The simulation box was sheared incrementally in the $x$ direction using a strain step
$\Delta\gamma = 2\times10^{-4}$, which  is the elongated dimension of the glass-crystal systems. After each affine shear increment, the particle positions were relaxed by conjugate-gradient energy minimization. The total applied strain was increased up to $\gamma=0.15$, allowing us to capture the elastic regime, the onset of yielding, and the subsequent post-yield response. This AQS protocol corresponds to the zero-temperature, quasistatic limit of mechanical deformation. In this sense, it provides an idealized description of deformation under very low-temperature and very slow-loading conditions, which would be difficult to access directly using finite-temperature sheared-cases.

\paragraph{Local mechanical response}
Local mechanical properties were evaluated using spherical frozen-matrix probes~\cite{Patinet2016,Barbot2018} to resolve
spatial variations in elastic stiffness and resistance to plastic deformation across the glassy and crystalline regions and their interfaces. This approach enables a direct comparison of the
local mechanical responses of these distinct environments under the same imposed shear.
Probe centres were distributed throughout the simulation box on a regular grid
with a spacing of approximately $8~\mathrm{\AA}$. Atoms within
$10~\mathrm{\AA}$ of each centre were allowed to relax nonaffinely,
while those in the surrounding shell between $10$ and
$20~\mathrm{\AA}$ followed the imposed affine deformation and
remained fixed during energy minimization. Each probe underwent
athermal quasistatic shear in the $xy$ plane with strain increments
$\Delta\gamma=2\times10^{-4}$ up to $\gamma=0.30$.

The local shear modulus $G$ was obtained by fitting
$\tau(\gamma)=G\gamma+C_0$ over $0\leq\gamma\leq0.005$, with a free
intercept $C_0$. 
The effective plastic strain estimates the nonelastic contribution to the imposed deformation by subtracting the elastic strain inferred from the stress increase and the initial local modulus. Assuming a constant elastic modulus, the effective plastic strain
at $\gamma^\ast=0.05$ was estimated as
\begin{equation}
    \gamma_{\mathrm{p}}(\gamma^\ast)
    =\gamma^\ast-\frac{\tau(\gamma^\ast)-\tau(0)}{G},
\end{equation}
where $\tau(0)$ is the measured initial stress.

Spatial maps were constructed by interpolating probe values onto
atomic positions using normalized Gaussian weights
$\exp(-d_{ip}^{\,2}/\sigma^2)$, where $d_{ip}$ is the periodic
minimum-image distance between atom $i$ and probe centre $p$.
A smoothing width $\sigma=15~\mathrm{\AA}$ and a cutoff of
$3\sigma$ were used.

\section{Result and discussion}
\subsection{Structural characterization of thermal history}
\textit{Interface characterization ---} To characterize the evolving crystalline--amorphous interface, we construct a continuous structural order parameter field following the Willard--Chandler approach \cite{WillardChandler}. This procedure transforms the discrete atomic configuration into a smooth scalar field, enabling an unambiguous determination of the instantaneous interface position and its roughness. The order parameter is defined as
\begin{equation}
    \varphi(\mathbf{r}) = \frac{\sum\limits_{i} f_i \exp\left( -\dfrac{|\mathbf{r} - \mathbf{r}_i|^2}{2\sigma_{\text{wc}}^2} \right)}{\sum\limits_{i} \exp\left( -\dfrac{|\mathbf{r} - \mathbf{r}_i|^2}{2\sigma_{\text{wc}}^2} \right)}
\end{equation}
where $\mathbf{r}_i$ denotes the positions of atom $i$, $\sigma_{\text{wc}}$ is the structural smoothing parameter, and $f_i$ is a binary structural indicator. Crystalline atoms were identified using the adaptive common neighbor analysis (a-CNA) implemented in the OVITO visualization and analysis package \cite{ovito, Stukowski_2012}, while all remaining atoms were classified as amorphous. The indicator variable is defined as:
\begin{equation}
    f_i = \begin{cases} 
      1 & \text{if atom $i$ is crystalline} \\
      0 & \text{if atom $i$ is amorphous (glassy)}
   \end{cases}
\end{equation}

The continuous order parameter field $\varphi(\mathbf{r})$ was evaluated on a $300 \times 100 \times 100$ regular grid. The crystalline–amorphous interface is uniquely defined by the isosurface where $\varphi(\mathbf{r}) = 0.5$. This mapping yields the local interface positions along the longitudinal direction, denoted as $h(y,z)$. 

The interface roughness ($\sigma_h$) is quantified by the root-mean-square (RMS) fluctuations of the interface height:
\begin{equation}
    \sigma_h = \sqrt{\langle h(y,z)^2 \rangle - \langle h(y,z) \rangle^2}
\end{equation}
where  $\langle \dots \rangle$ denotes an ensemble average over all spatial bins in the $yz$-plane.

\begin{figure}[h]
    \centering
\includegraphics[width=0.48\textwidth]{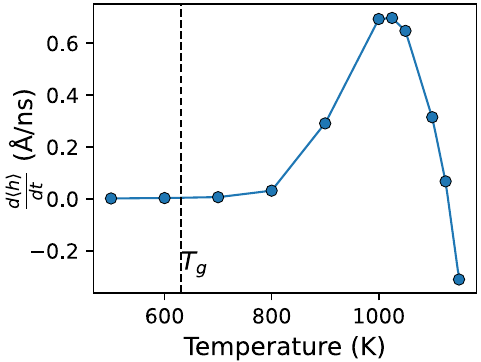}
  \caption{Interface velocity at different temperatures. The dashed line indicates the glass transition temperature, $T_g=\SI{630}{K}$.}
  \label{fig:Velocity_T}
\end{figure}

To characterize the crystalline--amorphous interface dynamics, we measured the interface morphology, growth velocity, and roughness over a range of temperatures. Figure~\ref{fig:Velocity_T} summarizes the temperature dependence of the interface structure and kinetics. 
The interface velocities were measured using conventional MD simulations in $NPT$ ensemble, without SGCMC transmutations. The initial amorphous configurations were prepared using the hybrid MD--SGCMC protocol described in the previous section. 

The interface velocity qualitatively agrees with experimental measurements \cite{InterfaceVelocity}; however, the maximum velocity is overestimated by approximately a factor of two (the experimental peak value is about 2.5~cm/s). This discrepancy is attributed to the use of a global thermostat in the $NPT$ simulations, which removes latent heat from the interface more rapidly than occurs physically, thereby artificially enhancing the interface growth rate \cite{Monk_2010}.

The interface velocity reaches its maximum at approximately $1000$~K, well above the glass transition temperature ($T_g\approx630$~K \cite{Filip26}). Consequently, crystal growth occurs predominantly while the amorphous phase behaves as a supercooled liquid. In this temperature range, the interface dynamics are largely insensitive to the structural state of the glass. This was verified by repeating the simulations using glasses prepared with protocols ranging from an instantaneous quench from 2000~K to 300~K to well-equilibrated glasses with an effective cooling rate of $10^8$~K/s, as well as several interface construction protocols. Within statistical accuracy, all preparation methods yielded identical interface velocities.

Since the interface velocity is known as a function of temperature, it can be combined with the thermal history of a material point [Fig.~\ref{fig:scheme}] to predict the total extent of crystal growth during a thermal cycle. For a symmetric crystal growing into the surrounding amorphous phase from both interfaces, the total crystal thickness is given by
\begin{equation}
    w_{\mathrm{cr}}
    =
    2\int v_h(T(t))\,dt.
\end{equation}
For a constant cooling rate of $10^8$~K/s, integrating the simulated interface velocity Fig.~\ref{fig:Velocity_T} over a cooling trajectory from 1125~K to 300~K yields a thermal pulse duration of approximately $8~\mu s$ and a crystal thickness growth of $w_{cr}\approx250$~nm. Starting the cooling from 900~K instead reduces the predicted crystal thickness growth to approximately 37~nm.

The present analysis applies to the growth of the equiatomic CuZr B2 phase, whose composition matches that of the surrounding glass. Consequently, interface propagation is controlled primarily by local atomic rearrangements and does not require long-range chemical diffusion. In contrast, the growth of phases with compositions different from that of the parent glass, such as FCC Cu, requires long-range redistribution of atomic species. Such diffusion-controlled growth is expected to proceed on substantially longer time scales and follow a different kinetic mechanism.

These observations also clarify the role of the glass preparation protocol. Since interface propagation occurs predominantly above $T_g$, the interface morphology is established before the material vitrifies and is subsequently frozen into the glassy structure upon cooling. The preparation protocol therefore has little influence on the formation of the crystalline--amorphous interface itself. In contrast, the mechanical properties of the resulting crystalline--amorphous composite are expected to remain strongly dependent on the structural state of the glass after vitrification. This distinction motivates the mechanical analysis presented in the following sections.

\begin{figure*}[t]
    \centering   \includegraphics[width=\textwidth]{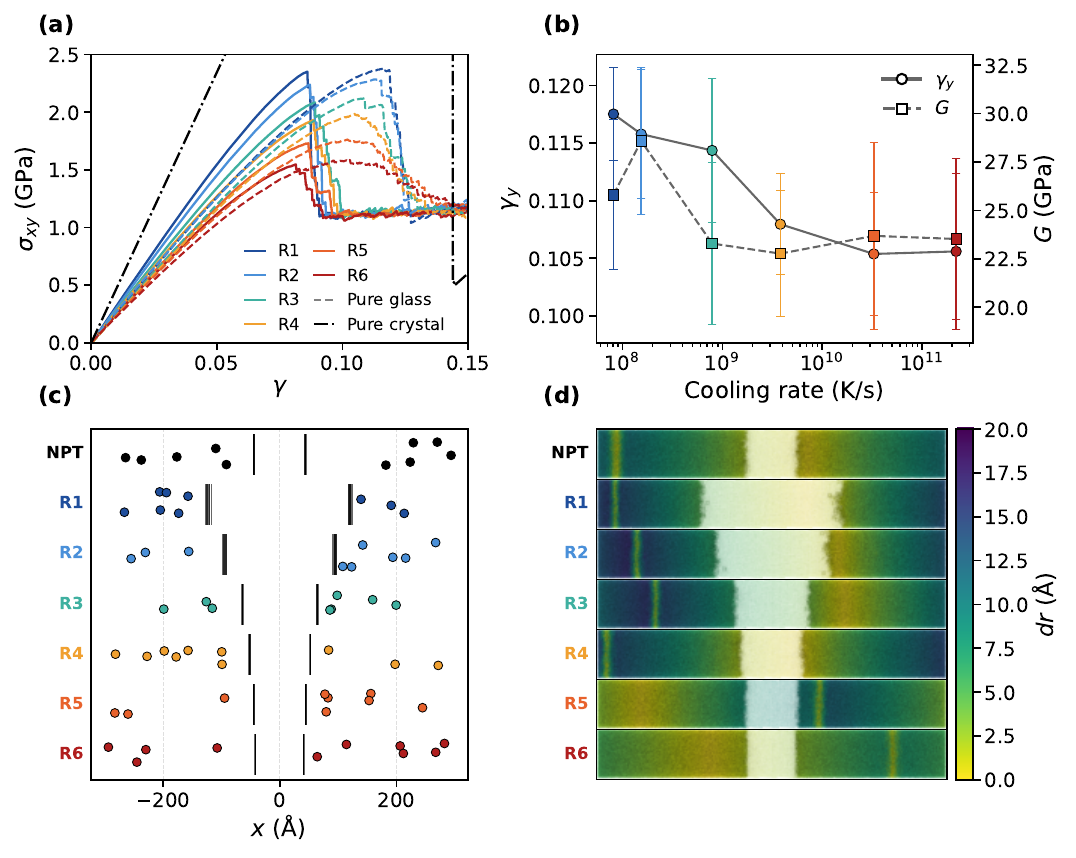}
    \vspace{-0.7 cm}
    \caption{a) Stress–strain curves of samples prepared at different cooling rates R1-R6 from slowest (blue) to fastest (red) (solid lines). Dashed lines show pure glass samples prepared at the same cooling rates, matched by color, and the dot-dashed line shows the pure crystal. 
    b) Elastic modulus and strain at the maximal stress for pure glasses prepared in different cooling rates.  
    c) Shear band positions (dots) and glass--crystal interfaces (vertical lines) for samples at different cooling rates. Each row shows multiple independent runs; vertical offsets of the dots are random. Data labeled NPT correspond  to a cooling rate of $6\times10^{10}~ \mathrm{K/s}$.
    d) Non-affine displacement fields during the maximum stress drop, marking the yielding strain.}
    \label{fig:StressR}
     \vspace{-0.6 cm}
\end{figure*}

\subsection{Influence of cooling rate on the mechanical response}
To investigate how the cooling rate and the resulting glass structure affect the mechanical response of glass–crystal systems, we performed athermal quasistatic shear (AQS) simulations on samples prepared using different cooling protocols (R1–R6). Their mechanical response was compared with that of pure glasses prepared using the same protocols.

\begin{figure*}[t]
    \centering
    \includegraphics[width=\linewidth]{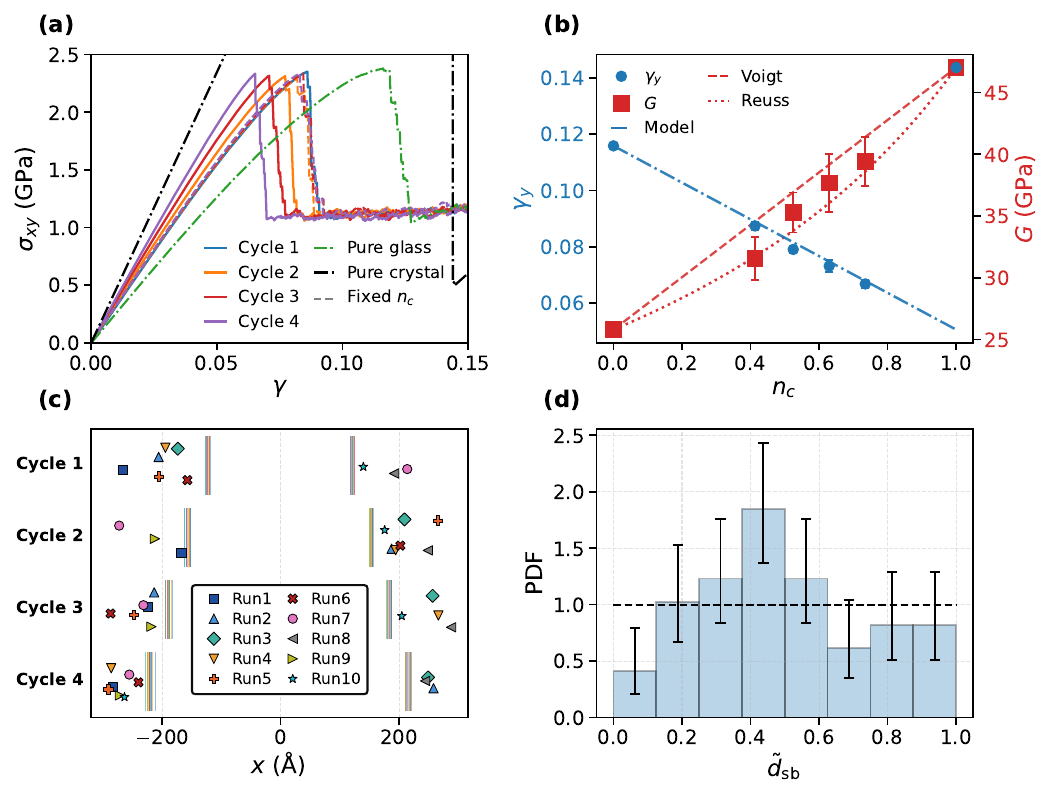}
    \vspace{-0.8 cm}
    \caption{(a) Stress–strain curves of the glass–crystal nanolaminate samples after the first, second, third and fourth thermal cycles, with crystalline fractions $n_c = 0.41$, 0.52, 0.63 and 0.73, respectively. The pure glass and pure crystal curves are shown for reference. Dashed lines (“Fixed $n_c$”) show samples in which part of the crystal layer was removed after each cycle to keep the crystalline fraction at its initial value, $n_c = 0.41$. (b) Elastic modulus and strain at the maximal stress for different crystalline fractions. Red dashed and dotted lines show Voigt ($G(n_c)=n_c G_{\mathrm{cr}}+(1-n_c)G_{\mathrm{gl}}$) and Reuss  ($G(n_c)^{-1}=n_c G_{\mathrm{cr}}^{-1}+(1-n_c)G_{\mathrm{gl}}^{-1}$) models. The blue dash-dotted line shows $\gamma_y(n_c)=(1-n_c)\gamma_{\mathrm{y,gl}}+n_c\sigma_{\mathrm{gl}}^{max}/G_{\mathrm{cr}}$. (c) Shear band positions (dots) and glass--crystal interfaces (vertical lines) for different thermal cycles. Each row shows multiple independent runs; the vertical positions of the dots are randomly offset. (d) Probability distribution of the shear band distance to the glass--crystal interface, normalized by the maximal possible distance within the glass region, $w_{\mathrm{gl}}/2$, Error bars indicate 68 \% Wilson confidence intervals and the dashed line represents a uniform distribution }
    \label{fig:ma}
\end{figure*}

The glass–crystal systems exhibit a higher elastic modulus than the corresponding pure glasses, reflecting the contribution of the stiffer crystalline phase (Fig.~\ref{fig:StressR}a). 
This stiffening is systematic across the range of cooling rates examined and is consistent with a simple rule-of-mixtures contribution from the crystalline slab. 
The maximum stress, on the other hand, remains comparable between the glass–crystal systems and their corresponding pure glasses. As expected, the maximum stress increases systematically with decreasing cooling rate, following the same trend observed in the pure glasses~\cite{Yue2018CoolingRate,Zhang2022ShearTransformations,makinen2025avalanches}. This similarity indicates that the strength of the composite continues to be controlled by the structural state of the glass, even in the presence of the crystalline region. The fact that the introduction of a crystalline region does not reduce the maximum stress may indicate that the crystalline–amorphous interface does not introduce an additional weak point in the material.

To further investigate this possibility, we analyzed the spatial distribution of shear bands across independent simulation runs (Fig.~\ref{fig:StressR}c). The shear bands consistently form within the glassy regions, without preferential localization near the crystalline–amorphous interfaces. Their positions vary from run to run, as typically observed in metallic glasses, but remain clearly separated from the interfaces. This is further illustrated by the non-affine displacement fields during the largest stress drop (Fig.~\ref{fig:StressR}d), which show that plastic deformation remains concentrated in the glass and does not intensify at the glass--crystal boundary. Taken together, the stress--strain response and the spatial localization of plasticity indicate that variations in cooling rate modify the mechanical stability and the population of plastic precursors inside the glass, while the crystalline--amorphous interface itself does not become the preferred site for shear-band initiation. The interface therefore appears mechanically neutral with respect to the onset of localization under the conditions examined here.

\subsection{Evolution of elastic and plastic response under thermal cycling}

To investigate how repeated thermal cycling affects the mechanical response of the glass--crystal system, we performed athermal quasistatic shear (AQS) simulations on samples subjected to four successive thermal cycles. During cycling, the crystalline fraction increases from $n_c=0.41$ after the first cycle to $n_c=0.73$ after the fourth cycle.

As shown in Fig.~\ref{fig:ma}a, the stress--strain curves exhibit a systematic increase in elastic modulus with the number of thermal cycles, while the maximum stress remains approximately unchanged. Consequently, the strain at which the maximum stress is reached decreases as the crystalline fraction increases. This trend is consistent with the growing contribution of the stiffer crystalline phase, which raises the overall stiffness of the composite and causes yielding to occur at progressively lower applied strains.

To isolate the effect of the crystalline fraction, we performed an additional set of simulations in which the crystalline region was reduced after each thermal cycle by removing several atomic layers from the crystal. Since the crystal has a perfectly periodic structure, this procedure allows us to adjust its thickness without introducing additional structural disorder. The crystalline fraction was thereby kept constant at its value after the first cycle ($n_c=0.41$). With this adjustment, the stress--strain curves obtained after different numbers of cycles collapse onto one another (dashed lines in Fig.~\ref{fig:ma}a). This clear collapse demonstrates that the changes in the macroscopic stress--strain response are primarily determined by the increase in crystalline fraction, rather than by other structural modifications induced by thermal cycling.

To quantify the contribution of the crystalline phase to the overall stiffness, we compare the measured elastic moduli with the Voigt and Reuss estimates (Fig.~\ref{fig:ma}b). These two models provide upper and lower bounds, respectively, for the effective modulus of a two-phase composite~\cite{Hill1952Elastic}. The Voigt model assumes uniform strain in both phases, whereas the Reuss model assumes uniform stress. The exact effective modulus depends on the geometry and spatial arrangement of the constituent phases. All measured values fall between these two bounds, indicating that the elastic response of the glass--crystal nanolaminate is consistent with the expected behavior of a two-phase composite.

In contrast to the elastic modulus, the maximum stress remains approximately constant with increasing crystalline fraction, suggesting that yielding is controlled by the glassy phase, while the crystalline phase remains predominantly elastic. This interpretation allows us to estimate the strain at maximum stress from the mechanical properties of the individual phases. At yielding, the glass reaches its maximum stress $\sigma_{\mathrm{gl}}^{\max}$ at a strain $\gamma_{\mathrm{y,gl}}$, while the crystal responds elastically, with a corresponding strain $\sigma_{\mathrm{gl}}^{\max}/G_{\mathrm{cr}}$. The resulting estimate for the macroscopic strain at yielding is therefore

\begin{equation}
    \gamma_y(n_c) =
    (1-n_c)\gamma_{\mathrm{y,gl}}
    + n_c\sigma_{\mathrm{gl}}^{\max}/G_{\mathrm{cr}}.
\end{equation}

As shown by the blue dash-dotted line in Fig.~\ref{fig:ma}b, this simple estimate agrees remarkably well with all measured values. This agreement supports the picture in which the glassy phase determines the onset of yielding, whereas the crystalline phase contributes primarily to the elastic response and remains elastic up to the point of macroscopic failure.

We also examined the spatial distribution of shear bands after different numbers of thermal cycles (Fig.~\ref{fig:ma}c). As in the samples prepared using different cooling protocols, shear bands form within the glassy regions, without preferential localization near the crystalline--amorphous interfaces. However, their positions vary between cycles, indicating that the glass structure is progressively reorganized during thermal cycling even when the crystalline fraction is the dominant factor controlling the macroscopic response. 

To quantify the spatial distribution of the shear band relative to the interfaces, we calculated the probability distribution of the shear-band distance from the nearest crystalline--amorphous interface, normalized by the maximum possible distance within the glassy region, $w_{\mathrm{gl}}/2$: $\tilde{d}_{\mathrm{sb}}=2d_{\mathrm{sb}}/w_{\mathrm{gl}}$ (Fig.~\ref{fig:ma}d). The resulting distribution is broadly consistent with a uniform spatial distribution, with no enhancement of shear-band occurrence near the interfaces. In fact, a local minimum is observed at the interface, although the relatively large statistical uncertainty prevents us from attributing significance to this feature. The limited number of independent runs results in substantial uncertainty, as reflected by the 68\% Wilson confidence intervals. Nevertheless, the distribution provides no evidence that the interfaces act as preferred sites for shear-band formation.

Overall, thermal cycling stiffens the composite and advances the onset of yielding mainly through the increase in crystalline fraction, while the spatial organization of plasticity remains governed by the evolving structure of the surrounding glass.

\begin{figure*}[t]    
 \centering   
    \includegraphics[width=\linewidth]{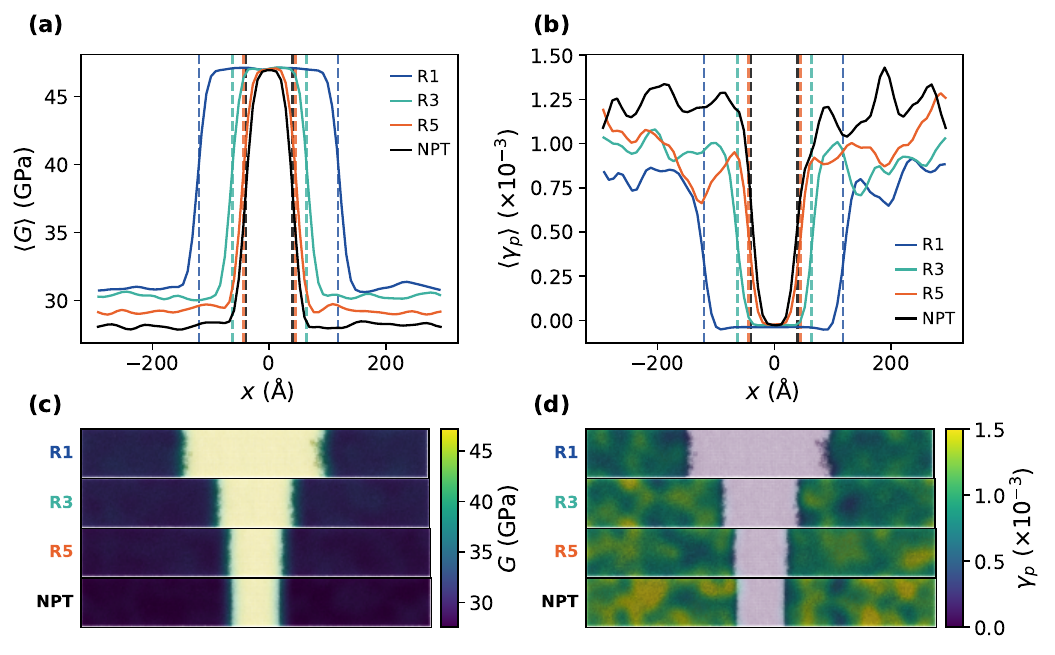}
    \vspace{-0.7 cm}
    \caption{Spatially resolved mechanical response across the glass--crystal
    interface for four preparation protocols (NPT, R1, R3, and R5).
    (a,b) Layer-averaged local shear modulus $\langle G\rangle$ and
    effective plastic strain $\langle\gamma_{\mathrm p}\rangle$ at
    $\gamma=0.05$, respectively, as functions of position along the
    interface normal. The vertical dashed lines indicate the interface
    positions. (c,d) Corresponding spatial maps of the local shear
    modulus and effective plastic strain, respectively.
    The mechanical response of the glass depends systematically on
    the preparation protocol, whereas that of the crystal remains
    nearly unchanged. Neither excess elastic softening nor enhanced
    effective plastic strain is observed at the interfaces within
    the spatial resolution of the analysis.}
    \label{fig:local_response}
\end{figure*}

\subsection{Local response across the glass--crystal interface}

To distinguish the mechanical contributions of the constituent phases
from those of the interface itself, we examine the spatially resolved
shear response of four samples spanning the cooling protocols
investigated in this study,
%\textcolor{blue}{\textbf{A.E.:} Could you please clarify what is meant by
%``from the $\mathrm{NPT}\,10^{5}$ reference''?} 
the glass ranges from $\mathrm{NPT}$ with rate  $6\times10^{12} ~\mathrm{K/s}$ and the swap-assisted protocols R1, R3, and R5. The present geometry
represents an elementary microstructural unit of an
amorphous--crystalline two-phase material, allowing us to
systematically investigate the influence of preparation history
on the local mechanical response of both the interface and the
surrounding glass.

In all four samples, the mean local shear modulus increases across
each interface from $28$--$31\,\mathrm{GPa}$ in the glass to
approximately $47\,\mathrm{GPa}$ in the crystal
(Fig.~\ref{fig:local_response}a,c).
The crystalline modulus is nearly independent of the preparation
protocol, although the spatial extent of the crystalline region
varies substantially and is largest in R1, corresponding to the
slowest effective cooling rate. In contrast, the modulus of the
glass exhibits a systematic dependence on preparation history,
with the lowest value in the $\mathrm{NPT}$  sample  and
the highest in R1, reflecting the greater elastic stiffness of
well-annealed glasses compared with rapidly quenched ones.
Despite the pronounced elastic contrast between the two phases,
the modulus evolves between the corresponding bulk values without
a systematic interfacial minimum. Thus, within the spatial
resolution of the present analysis, the glass--crystal interface
does not constitute a mechanically soft interphase.

The effective plastic strain provides a complementary measure of
the spatial heterogeneity of the incipient plastic response.
At an imposed shear strain of $\gamma=0.05$,
$\langle\gamma_{\mathrm p}\rangle$ remains close to zero in the
crystal and is of the order of $10^{-3}$ in the glass
(Fig.~\ref{fig:local_response}b).
The glass therefore exhibits a measurable departure from the
initial linear elastic response, corresponding to approximately
$2\%$ of the imposed strain. Although this departure is consistent
with the activation of local atomic rearrangements within the
nominally elastic regime, contributions from nonlinear elasticity
cannot be excluded. Notably, the effective plastic strain in the
glass decreases with increasing structural stability, accompanied
by an increase in the local shear modulus. 
The dependence of plastic strain accumulation prior to macroscopic yielding on the structural stability of metallic glasses is consistent with recent observations~\cite{makinen2026growth}.
The corresponding
spatial maps (Fig.~\ref{fig:local_response}d) reveal heterogeneous
regions of enhanced $\gamma_{\mathrm p}$ distributed throughout
the amorphous phase, while the layer-averaged profiles exhibit
no systematic enhancement at either glass--crystal interface.
The nature of the interface and its local mechanical response remain
largely unchanged upon repeated heating--cooling cycles, despite the
systematic increase in the crystalline fraction and the associated
migration of the interface. In particular, neither interfacial
softening nor enhanced effective plastic strain emerges following
thermal cycling (see Supplementary Material, Fig.~S1). These observations suggest that the spatial
heterogeneity of the incipient plastic response is predominantly
inherited from the structural state of the glass, rather than being
imposed by the presence of the interface alone.

The distinction between elastic contrast and interfacial mechanical
response is particularly relevant in the broader context of
amorphous--crystalline composites. Lyu et al.~\cite{Lyu2021}
showed that the effective elastic response of CuZr-based glass
composites is largely governed by the relative fractions of the
constituent phases, whereas mechanical dissipation depends on the
microstructure and loading conditions. They also observed enhanced
non-affine displacements near crystalline inclusions and interfacial
sliding under certain loading and temperature conditions. These
observations highlight the role of the microscopic state of the
interface in accommodating the mechanical contrast between the
two phases.

In this context, the interface formation and preparation protocols
deserve particular attention. In Ref.~\cite{Lyu2021}, crystalline
regions were introduced into a previously prepared glass, followed
by thermal relaxation. Here, the swap-assisted preparation protocols employed in the present study provide access to substantially slower effective
cooling rates, allowing for enhanced configurational relaxation.
Such relaxation may facilitate the accommodation of local structural
mismatch and residual stresses across the interface during
solidification and subsequent vitrification. This may partly
account for the absence of detectable interfacial softening or
enhanced effective plastic strain in the present systems.
The mechanical role of the glass--crystal interface therefore
appears to depend not only on the elastic contrast between the
constituent phases, but also on the conditions under which the
interface is formed and the structural stability of the surrounding
glass. These considerations are particularly important for
understanding the population and spatial distribution of plastic
precursors in thermally processed amorphous--crystalline materials.

These observations are particularly relevant to laser powder bed
fusion of metallic glasses, where repeated thermal cycling can
produce partially crystallized heat-affected zones
\cite{LaserRemelting2022,sohrabi2021char}.
Under comparable local shear stresses, the measured elastic contrast
implies that the glass accommodates $1.5$--$1.7$ times the elastic
shear strain of the crystal. The absence of interfacial softening
suggests that crystalline reinforcement can be achieved without
introducing a mechanically weak interphase. From a materials-design
perspective, these results highlight the importance of controlling
not only the crystalline fraction but also the structural stability
of the glass and the conditions of interface formation to tailor
strain partitioning and plastic deformation in additively
manufactured metallic glasses.

\section{Conclusion}
The present model represents an elementary amorphous--crystalline interface unit of a partially crystallized metallic glass, such as those generated locally by repeated thermal cycling during additive manufacturing. By isolating a single well-defined crystalline--amorphous junction, we can examine this local building block independently and separate the kinetics of interface evolution from its subsequent mechanical role. Importantly, the model also allows us to disentangle the effects of sample preparation, glass stability, and interface stability on the population and spatial organization of plastic precursors. We show that thermal cycling and crystalline fraction strongly modify the macroscopic stiffness and yielding behavior, while the interface itself does not necessarily act as a mechanically weak layer. Instead, the onset and localization of plasticity remain strongly coupled to the structural state of the surrounding glass and to the stability of the interface created by the preparation protocol.

This separation between interface kinetics and mechanical response emerges clearly from our simulations. 
Crystal growth occurs predominantly while the amorphous phase is still a supercooled liquid (the interface velocity peaks near 1000\,K, well above \(T_g\)). As a result, the growth rate is largely insensitive to the prior thermal history of the glass. Once the system is cooled below \(T_g\), however, the mechanical properties retain the memory of the glass preparation protocol. From the perspective of additive manufacturing, the extent of crystallization that develops in a heat-affected zone is therefore governed mainly by the time spent above \(T_g\), whereas the subsequent plastic response depends on both the crystalline fraction that has accumulated and the structural state of the glass that vitrifies around it.

Repeated thermal cycling increases the crystalline fraction (from \(n_c \approx 0.41\) after the first cycle to \(n_c \approx 0.73\) after the fourth) and systematically raises the elastic modulus, shifting the onset of yielding to lower strains while leaving the maximum stress basically unchanged. The control experiments in which the crystalline slab was thinned after each cycle to keep \(n_c\) fixed demonstrate that this macroscopic stiffening and earlier yielding are driven primarily by the growing crystal rather than by other structural changes induced by the cycles. At the same time, the locations of shear bands are different from cycle to cycle, indicating that the glass itself is being reorganized. The crystalline fraction therefore sets the overall elastic response and the strain at which the maximum stress is reached, while the detailed spatial pattern of plasticity remains sensitive to the evolving structure of the glass.

A central finding of this work is that plastic deformation does not localize at the crystalline--amorphous interfaces. Shear bands form inside the glassy regions across all cooling rates and thermal cycles examined, and local probe measurements show neither a modulus minimum nor an excess of plastic strain at the interfaces. The modulus rises smoothly from the glass values (approximately 28--31\,GPa) to the crystalline plateau (approximately 47\,GPa) without any drop, and the effective plastic strain remains low inside the crystal while showing only the heterogeneity already present inside the glass. This trend differs from previous atomistic studies in which crystalline--amorphous interfaces acted as preferred sites for shear-band nucleation. In those cases the interfaces were often introduced as pre-existing defects or formed under conditions that left them mechanically weak. In the present model the interfaces grow into a supercooled liquid. Their structure is established above \(T_g\) and is then frozen in upon vitrification. Under these AM-like conditions, the interface is not a site of soft spots. This is shown with the elastic contrast between the crystal and the glass. The onset and spatial organization of plasticity remain governed by the softer glassy matrix and by the stability of the interface created during preparation. 

These results have direct implications for additive manufacturing of metallic glasses as partial crystallization in the heat-affected zones is difficult to avoid completely. The present work suggests that the presence of crystalline regions does not automatically create weak interfaces that trigger premature stress localization. The mechanical response will instead depend on the crystalline fraction that accumulates over successive thermal cycles and on the structure of the glass that solidifies around the crystals. Both of these features in principle can be influenced by tuning AM process parameters to control the local thermal history. By isolating a well-defined crystalline--amorphous building block, the present approach provides a clear atomistic picture of how thermal history couples to stiffness, yielding and the spatial organization of plasticity, offering a useful reference for interpreting and guiding the processing of additively manufactured metallic glasses.

\section*{Acknowledgments}
AE and SB are supported by the European Union Horizon 2020 research and innovation program under grant agreement no. 857470 and from the European Regional Development Fund via the Foundation for Polish Science International Research Agenda PLUS program grant No. MAB PLUS/2018/8.
SB acknowledges support from the National Science Center in Poland via SONATA BIS grant DEC-2023/50/E/ST3/00569 (PI: SB). 
DK, ADSP, SB acknowledge support from the Foundation for Polish 
Science through the FIRST TEAM project ``Projektowanie Ulepszonych Szkieł Metalicznych"  (FENG.02.02-IP.05-0177/23; PI: SB), implemented under the 2.2 First Team  program of the Foundation for Polish Science and co-financed 
by the European Union from the European Funds for Smart 
Economy 2021–2027 (FENG). 
We gratefully acknowledge Polish high-performance computing infrastructure PLGrid (HPC Center: ACK Cyfronet AGH) for providing computer facilities and support within computational grant no. PLG/2026/019889.

\bibliographystyle{unsrt}
\bibliography{references}

\begin{thebibliography}{10}

\bibitem{Cheng2011Structure}
Y.~Q. Cheng and E.~Ma.
\newblock Atomic-level structure and structure--property relationship in metallic glasses.
\newblock {\em Progress in Materials Science}, 56:379--473, 2011.

\bibitem{Qiao2019Heterogeneities}
J.~C. Qiao, Q.~Wang, J.~M. Pelletier, H.~Kato, R.~Casalini, D.~Crespo, E.~Pineda, Y.~Yao, and Y.~Yang.
\newblock Structural heterogeneities and mechanical behavior of amorphous alloys.
\newblock {\em Progress in Materials Science}, 104:250--329, 2019.

\bibitem{makinen2025bayesian}
Tero M{\"a}kinen, Anshul~DS Parmar, Silvia Bonfanti, and Mikko~J Alava.
\newblock Bayesian exploration of the composition space of cuzral metallic glasses for mechanical properties.
\newblock {\em npj Computational Materials}, 11(1):96, 2025.

\bibitem{sohrabi2021char}
N.~Sohrabi, J.~Jhabvala, G.~Kurtuldu, M.~Stoica, A.~Parrilli, et~al.
\newblock Characterization, mechanical properties and dimensional accuracy of a zr-based bulk metallic glass manufactured via laser powder-bed fusion.
\newblock {\em Materials \& Design}, 199:109400, 2021.

\bibitem{zhang2021zrcu50}
P.~Zhang, C.~Zhang, D.~Ouyang, and L.~Liu.
\newblock Enhancement of plasticity and toughness of 3d printed binary zr50cu50 bulk metallic glass composite by deformation-induced martensitic transformation.
\newblock {\em Scripta Materialia}, 192:7, 2021.

\bibitem{Ren2025AMReview}
Jiapeng Ren, Dongsheng Wang, Xuehua Wu, and Youwen Yang.
\newblock Laser-based additive manufacturing of bulk metallic glasses: A review on principle, microstructure and performance.
\newblock {\em Materials \& Design}, 252:113750, 2025.

\bibitem{Sohrabi2024Manufacturing}
Sajad Sohrabi, Jianan Fu, Luyao Li, Yu~Zhang, Xin Li, Fei Sun, Jiang Ma, and Wei~Hua Wang.
\newblock Manufacturing of metallic glass components: Processes, structures and properties.
\newblock {\em Progress in Materials Science}, 144:101283, 2024.

\bibitem{bonfanti2025recent}
Silvia Bonfanti, Ralf Busch, Jesper Byggm{\"a}star, Jeppe~C Dyre, J{\"u}rgen Eckert, Spencer Fajardo, Michael~L Falk, Isabella Gallino, Jamie~J Kruzic, Jiayin Lu, et~al.
\newblock Recent advances in metallic glasses.
\newblock {\em arXiv preprint arXiv:2512.16590}, 2025.

\bibitem{liu2020}
H.~Liu et~al.
\newblock Crystallization in additive manufacturing of metallic glasses: A review.
\newblock {\em Additive Manufacturing}, 36:101568, 2020.

\bibitem{madge2021}
Shantanu~V Madge and A~Lindsay Greer.
\newblock Laser additive manufacturing of metallic glasses: issues in vitrification and mechanical properties.
\newblock {\em Oxford Open Materials Science}, 1(1):itab015, 2021.

\bibitem{zrodowski2023}
L.~Zrodowski, R.~Wroblewski, M.~Leonowicz, et~al.
\newblock How to control the crystallization of metallic glasses during laser powder bed fusion? towards part-specific 3d printing of in situ composites.
\newblock {\em Additive Manufacturing}, 76:103775, 2023.

\bibitem{Yang2025LaserAM}
Qingyun Yang, Zhenyu Liu, Peilei Zhang, Songyun Ma, Tianzhu Sun, Ruifeng Li, Qinghua Lu, Hua Yan, Haichuan Shi, and Mingchuan Li.
\newblock Laser additive manufacturing {CuZr} based bulk metallic glasses: Simulations and experiments.
\newblock {\em Journal of Alloys and Compounds}, 1011:178467, 2025.

\bibitem{Shen2018LaserCrystallization}
Yiyu Shen, Yingqi Li, and Hai-Lung Tsai.
\newblock Evolution of crystalline phase during laser processing of {Zr}-based metallic glass.
\newblock {\em Journal of Non-Crystalline Solids}, 481:299--305, 2018.

\bibitem{Hadibeik2024HeatInput}
{Hadibeik, Sepide and Gingl, Emanuel and Schretter, Lukas and Bochtler, Benedikt and Li, Jiehua and Gammer, Christoph and Hohenwarter, Anton and Spieckermann, Florian and Eckert, Jürgen}.
\newblock Semi-analytical and experimental heat input study of additively manufactured {Zr}-based bulk metallic glass: Insights into nano- and global-scale relaxation and crystallization.
\newblock {\em Additive Manufacturing}, 89:104295, 2024.

\bibitem{ouyang2021cryst}
D.~Ouyang, P.~Zhang, C.~Zhang, and L.~Liu.
\newblock Understanding of crystallization behaviors in laser 3d printing of bulk metallic glasses.
\newblock {\em Applied Materials Today}, 23:100988, 2021.

\bibitem{Ericsson2021Crystallization}
A.~Ericsson, V.~Pacheco, J.~J. Marattukalam, R.~M. Dalgliesh, A.~R. Rennie, M.~Fisk, and M.~Sahlberg.
\newblock Crystallization of a {Zr}-based metallic glass produced by laser powder bed fusion and suction casting.
\newblock {\em Journal of Non-Crystalline Solids}, 571:120891, 2021.

\bibitem{yang2022}
Z.~Yang, M.~Markl, and C.~Korner.
\newblock Predictive simulation of bulk metallic glass crystallization during laser powder bed fusion.
\newblock {\em Additive Manufacturing}, 59:103121, 2022.

\bibitem{sohrabi2024cryst}
N.~Sohrabi, T.~Ivas, J.~Jhabvala, J.~E.~K. Schawe, J.~F. Loffler, H.~Ghasemi-Tabasi, and R.~E. Loge.
\newblock Quantitative prediction of crystallization in laser powder bed fusion of a zr-based bulk metallic glass with high oxygen content.
\newblock {\em Materials \& Design}, 239:112744, 2024.

\bibitem{best2019periodicity}
J.~P. Best, Z.~Evenson, F.~Yang, A.~C. Dippel, M.~Stolpe, O.~Gutowski, M.~T. Hasib, X.~P. Li, and J.~J. Kruzic.
\newblock Structural periodicity in laser additive manufactured zr-based bulk metallic glass.
\newblock {\em Applied Physics Letters}, 115:031902, 2019.

\bibitem{jiang2022}
Q.~Jiang, P.~Zhang, J.~Tan, Z.~Yu, Y.~Tian, S.~Ma, and D.~Wu.
\newblock Influence of the microstructure on mechanical properties of slm additive manufacturing fe-based bulk metallic glasses.
\newblock {\em Journal of Alloys and Compounds}, 894:162525, 2022.

\bibitem{luo2026data}
Xuliang Luo, Tero M{\"a}kinen, Wenyi Huo, Silvia Bonfanti, Zhehao Chen, Kenichiro Mizohata, Kostas Sarakinos, and Mikko Alava.
\newblock Data-driven prediction of thin-film metallic glass forming ability via bayesian classification and experimental verification in the cu--zr--al system.
\newblock {\em RSC advances}, 16(43):54061--54075, 2026.

\bibitem{Best2022StructuralAnalysis}
James~P. Best, Keita Nomoto, Fan Yang, Bosong Li, Moritz Stolpe, Luyang Zeng, Zach Evenson, Christoph Hugenschmidt, Xiaopeng Li, Simon~P. Ringer, and Jamie~J. Kruzic.
\newblock Advanced structural analysis of a laser additive manufactured {Zr}-based bulk metallic glass along the build height.
\newblock {\em Journal of Materials Science}, 57:9678--9692, 2022.

\bibitem{Pacheco2020ThermalStability}
Victor Pacheco, Dennis Karlsson, Jithin~James Marattukalam, Moritz Stolpe, et~al.
\newblock Thermal stability and crystallization of a {Zr}-based metallic glass produced by suction casting and selective laser melting.
\newblock {\em Journal of Alloys and Compounds}, 825:153995, 2020.

\bibitem{Qiao2016Composites}
J.~W. Qiao, H.~Jia, and P.~K. Liaw.
\newblock Metallic glass matrix composites.
\newblock {\em Materials Science and Engineering: R: Reports}, 100:1--69, 2016.

\bibitem{Hofmann2008Composites}
Douglas~C. Hofmann, Jin-Yoo Suh, Aaron Wiest, Gang Duan, Mary-Laura Lind, Marios~D. Demetriou, and William~L. Johnson.
\newblock Designing metallic glass matrix composites with high toughness and tensile ductility.
\newblock {\em Nature}, 451:1085--1089, 2008.

\bibitem{shi2008}
Yunfeng Shi and Michael~L. Falk.
\newblock A computational analysis of the deformation mechanisms of a nanocrystal--metallic glass composite.
\newblock {\em Acta Materialia}, 56(5):995--1000, 2008.

\bibitem{kalcher2017}
Constanze Kalcher, Tobias Brink, Jochen Rohrer, Alexander Stukowski, and Karsten Albe.
\newblock Interface-controlled creep in metallic glass composites.
\newblock {\em Acta Materialia}, 141:251--260, 2017.

\bibitem{Feng2019InterfaceShear}
S.~D. Feng, L.~Li, K.~C. Chan, L.~Qi, L.~Zhao, L.~M. Wang, and R.~P. Liu.
\newblock Control of shear band dynamics in {Cu50Zr50} metallic glass by introducing amorphous-crystalline interfaces.
\newblock {\em Journal of Alloys and Compounds}, 770:896--905, 2019.

\bibitem{Cui2018InterfaceShear}
Yan Cui, Yoji Shibutani, Ping Huang, Fei Wang, Kewei Xu, and Tianjian Lu.
\newblock Interface-related shear banding deformation of amorphous/crystalline {CuZr/Cu} nanolaminates by molecular dynamics simulations.
\newblock {\em Materials Transactions}, 59:230--236, 2018.

\bibitem{Song2017Nanolaminates}
H.~Y. Song, J.~J. Xu, Y.~G. Zhang, S.~Li, D.~H. Wang, and Y.~L. Li.
\newblock Molecular dynamics study of deformation behavior of crystalline {Cu}/amorphous {Cu50Zr50} nanolaminates.
\newblock {\em Materials \& Design}, 127:173--182, 2017.

\bibitem{Pauly2009Heterogeneities}
S.~Pauly, G.~Liu, G.~Wang, U.~K{\"u}hn, N.~Mattern, and J.~Eckert.
\newblock Microstructural heterogeneities governing the deformation of {Cu47.5Zr47.5Al5} bulk metallic glass composites.
\newblock {\em Acta Materialia}, 57:5445--5453, 2009.

\bibitem{Sopu2018Nanolaminates}
D.~{\c{S}}opu, K.~Albe, and J.~Eckert.
\newblock Metallic glass nanolaminates with shape memory alloys.
\newblock {\em Acta Materialia}, 159:344--351, 2018.

\bibitem{wang2021}
X.~Y. Wang, S.~D. Feng, L.~Qi, W.~Gao, and S.~L. Zhang.
\newblock Mechanical properties of {Cu50Zr50} amorphous/{B2-CuZr} crystalline composites studied by molecular dynamic method.
\newblock {\em Journal of Non-Crystalline Solids}, 568:120942, 2021.

\bibitem{Lyu2021}
Guo-Jian Lyu, Ji-Chao Qiao, Yao Yao, Yun-Jiang Wang, Julien Morthomas, Claudio Fusco, and David Rodney.
\newblock Microstructural effects on the dynamical relaxation of glasses and glass composites: A molecular dynamics study.
\newblock {\em Acta Materialia}, 220:117293, 2021.

\bibitem{Amigo2024Nanolaminates}
Nicol{\'a}s Amigo.
\newblock Tensile deformation of metallic glass and shape memory alloy nanolaminates.
\newblock {\em Journal of Non-Crystalline Solids}, 635:123011, 2024.

\bibitem{Ding2014SoftSpots}
Jun Ding, Sylvain Patinet, Michael~L. Falk, Yongqiang Cheng, and Evan Ma.
\newblock Soft spots and their structural signature in a metallic glass.
\newblock {\em Proceedings of the National Academy of Sciences}, 111:14052--14056, 2014.

\bibitem{Wang2018ElasticHeterogeneity}
N.~Wang, J.~Ding, F.~Yan, M.~Asta, R.~O. Ritchie, and L.~Li.
\newblock Spatial correlation of elastic heterogeneity tunes the deformation behavior of metallic glasses.
\newblock {\em npj Computational Materials}, 4:19, 2018.

\bibitem{Wang2018SoftSpots}
B.~Wang, L.~Luo, E.~Guo, Y.~Su, M.~Wang, R.~O. Ritchie, F.~Dong, L.~Wang, J.~Guo, and H.~Fu.
\newblock Nanometer-scale gradient atomic packing structure surrounding soft spots in metallic glasses.
\newblock {\em npj Computational Materials}, 4:41, 2018.

\bibitem{PhysRevLett.102.245501}
Y.~Q. Cheng, E.~Ma, and H.~W. Sheng.
\newblock Atomic level structure in multicomponent bulk metallic glass.
\newblock {\em Phys. Rev. Lett.}, 102:245501, Jun 2009.

\bibitem{atomsk}
Pierre Hirel.
\newblock Atomsk: A tool for manipulating and converting atomic data files.
\newblock {\em Computer Physics Communications}, 197:212--219, 2015.

\bibitem{Patinet2016}
Sylvain Patinet, Damien Vandembroucq, and Michael~L. Falk.
\newblock Connecting local yield stresses with plastic activity in amorphous solids.
\newblock {\em Physical Review Letters}, 117:045501, 2016.

\bibitem{Barbot2018}
Armand Barbot, Matthias Lerbinger, Anier Hernandez-Garcia, Reinaldo Garc{\'i}a-Garc{\'i}a, Michael~L. Falk, Damien Vandembroucq, and Sylvain Patinet.
\newblock Local yield stress statistics in model amorphous solids.
\newblock {\em Physical Review E}, 97:033001, 2018.

\bibitem{WillardChandler}
Adam~P. Willard and David Chandler.
\newblock Instantaneous liquid interfaces.
\newblock {\em The Journal of Physical Chemistry B}, 114(5):1954--1958, 2010.
\newblock PMID: 20055377.

\bibitem{ovito}
Alexander Stukowski.
\newblock {Visualization and analysis of atomistic simulation data with OVITO-the Open Visualization Tool}.
\newblock {\em {MODELLING AND SIMULATION IN MATERIALS SCIENCE AND ENGINEERING}}, {18}({1}), {JAN} {2010}.

\bibitem{Stukowski_2012}
Alexander Stukowski.
\newblock Structure identification methods for atomistic simulations of crystalline materials.
\newblock {\em Modelling and Simulation in Materials Science and Engineering}, 20(4):045021, may 2012.

\bibitem{InterfaceVelocity}
Q.~Wang, Li-Min Wang, M.~Z. Ma, S.~Binder, T.~Volkmann, D.~M. Herlach, J.~S. Wang, Q.~G. Xue, Y.~J. Tian, and R.~P. Liu.
\newblock Diffusion-controlled crystal growth in deeply undercooled melt on approaching the glass transition.
\newblock {\em Phys. Rev. B}, 83:014202, Jan 2011.

\bibitem{Monk_2010}
J~Monk, Y~Yang, M~I Mendelev, M~Asta, J~J Hoyt, and D~Y Sun.
\newblock Determination of the crystal-melt interface kinetic coefficient from molecular dynamics simulations.
\newblock {\em Modelling and Simulation in Materials Science and Engineering}, 18(1):015004, dec 2009.

\bibitem{Filip26}
Filip Ka\ifmmode~\acute{s}\else \'{s}\fi{}kosz, Rene Alvarez-Donado, Mikko Alava, Anshul D.~S. Parmar, and Silvia Bonfanti.
\newblock Transmutation-accelerated sampling method for multicomponent zrcu(al) metallic glasses.
\newblock {\em Phys. Rev. E}, 114:014117, Jul 2026.

\bibitem{Yue2018CoolingRate}
X.~X. Yue, C.~T. Liu, S.~Y. Pan, A.~Inoue, P.~K. Liaw, and Cang Fan.
\newblock Effect of cooling rate on structures and mechanical behavior of {Cu50Zr50} metallic glass: A molecular-dynamics study.
\newblock {\em Physica B: Condensed Matter}, 547:48--54, 2018.

\bibitem{Zhang2022ShearTransformations}
Zhen Zhang, Jun Ding, and Evan Ma.
\newblock Shear transformations in metallic glasses without excessive and predefinable defects.
\newblock {\em Proceedings of the National Academy of Sciences}, 119:e2213941119, 2022.

\bibitem{makinen2025avalanches}
Tero M{\"a}kinen, Anshul~DS Parmar, Silvia Bonfanti, and Mikko~J Alava.
\newblock Avalanches in cu-zr-al metallic glasses.
\newblock {\em Physical Review E}, 111(1):014107, 2025.

\bibitem{Hill1952Elastic}
R.~Hill.
\newblock The elastic behaviour of a crystalline aggregate.
\newblock {\em Proceedings of the Physical Society. Section A}, 65:349--354, 1952.

\bibitem{makinen2026growth}
Tero M{\"a}kinen, Anshul~DS Parmar, Silvia Bonfanti, and Mikko~J Alava.
\newblock Growth and prediction of plastic strain in metallic glasses.
\newblock {\em Physical Review Materials}, 10(2):025601, 2026.

\bibitem{LaserRemelting2022}
Johan Lindwall, Anders Ericsson, Jithin~James Marattukalam, Carl~Johan Hassila, Dennis Karlsson, Martin Sahlberg, Martin Fisk, and Andreas Lundb{\"a}ck.
\newblock Simulation of phase evolution in a zr-based glass forming alloy during multiple laser remelting.
\newblock {\em Journal of Materials Research and Technology}, 16:1165--1178, 2022.

\end{thebibliography}

\end{document}